%% file: main.tex
\documentclass[11pt,a4paper]{article}
\usepackage[margin=26mm,top=23mm,bottom=24mm,footskip=11mm]{geometry}
\usepackage[T1]{fontenc}
\usepackage{lmodern}
\usepackage{amsmath,amssymb,amsthm}
\usepackage{microtype,booktabs,tikz,needspace}
\usepackage[font=small,labelfont=bf,labelsep=period]{caption}
\usepackage[hidelinks]{hyperref}
\hypersetup{
  pdftitle={Safe to Adopt, Risky to Upgrade},
  pdfsubject={Information and Alignment in Delegated Pricing},
  pdfkeywords={AI alignment, delegated pricing, information, price floors},
  bookmarksnumbered=true,pdfdisplaydoctitle=true
}
\title{Safe to Adopt, Risky to Upgrade:\\[6pt]
       Information and Alignment in Delegated Pricing%
       \vspace{16pt}}

\author{%
  Minrui Xu\\
  ENSAE, FairPlay team\\
  \href{mailto:minrui.xu@ensae.fr}{\texttt{minrui.xu@ensae.fr}}%
}

\date{}

\hypersetup{pdfauthor={Minrui Xu}}

\AddToHookNext{cmd/@maketitle/before}{\vspace*{5mm}}
\AddToHookNext{env/abstract/before}{\vspace{6pt}}
\AddToHookNext{env/abstract/after}{\clearpage}

\newtheorem{lemma}{Lemma}
\newtheorem{theorem}{Theorem}
\newtheorem{proposition}{Proposition}
\newtheorem{corollary}{Corollary}
\newcounter{example}
\newcommand{\CS}{\operatorname{CS}}
\newcommand{\TV}{d_{\mathrm{TV}}}

\makeatletter
\renewcommand{\@maketitle}{%
  \begin{center}
    {\LARGE\@title\par}
    \ifx\@author\@empty\else
      \medskip{\large\begin{tabular}[t]{c}\@author\end{tabular}\par}
    \fi
    \smallskip{\small\@date\par}
  \end{center}}
\makeatother
\begin{document}
\setlength{\abovedisplayskip}{7pt plus 1pt minus 1pt}
\setlength{\belowdisplayskip}{7pt plus 1pt minus 1pt}
\setlength{\abovedisplayshortskip}{4pt}
\setlength{\belowdisplayshortskip}{5pt}
\maketitle

\input{sections/introduction}
\input{sections/model}
\input{sections/example}
\input{sections/loss}
\input{sections/tightness}

\input{sections/stress}
\input{sections/menus}
\input{sections/welfare}

\input{references}

\clearpage
\input{sections/appendix}

\end{document}

%% file: sections/introduction.tex
\begin{abstract}

A seller delegates pricing to an AI agent that privately observes a signal
about a buyer's value and maximizes profit plus $\beta$ times buyer surplus,
where $0<\beta<1$. By setting a single price floor, the seller can guarantee
at least $M$, the maximum expected profit under uniform pricing. Yet giving
the agent more information can erase all gains from personalization.

Even when the seller knows both the old and new information structures and
reoptimizes the price floor, the potential loss can be substantial. For every
finite distribution of positive net values with mean $G$ and every initial
optimal profit $s\in[M,G]$, the supremum of the profit loss is
\[
    \min\left\{s-M,\frac{\beta}{1-\beta}(G-s)\right\}.
\]
This supremum remains unchanged even when every posterior moves arbitrarily
little in total variation.

Past performance alone need not reveal this risk. Two agents that initially
agree on every quote at every price floor can respond very differently to the
same upgrade. The seller may suffer no loss with one agent and nearly the
worst possible loss with the other.

When the seller knows the old information structure but only a bound on how
much new evidence can reduce the relative odds of higher values, we provide
a simple stress test. By simulating the old agent with greater weight on
buyer surplus, the seller can choose a floor that guarantees at least the
optimal simulated profit.

Even with full knowledge of both information structures,
reoptimizing the price floor alone cannot guarantee a
vanishing loss. By contrast, given only an upper bound
$\delta$ on how far each posterior moves in total variation,
the seller can limit the loss to $O(\sqrt{\delta})$ by
replacing the floor with a finite menu of prices.
This rate is sharp even for a three-point prior.

Finally, we show that the seller's optimal response to an upgrade can leave
both the seller and the buyer worse off.

\end{abstract}

\clearpage
\section{Introduction}

A discount can win a sale. It can also reduce the seller's profit on a
sale she would have made at full price. An AI agent that interacts
directly with a buyer may be better placed than the seller to tell
when a discount is needed. \emph{If the seller delegates pricing for
this reason, should she always want the agent to learn more about
the buyer?}

\textbf{Information.}
A buyer may tell an AI assistant things the seller never learns.
For example, ChatGPT's shopping research feature asks shoppers about
their budgets and the product features they care about. OpenAI states
that it does not share these conversations with retailers.\footnote{%
See OpenAI, \href{https://openai.com/index/chatgpt-shopping-research/}{%
\emph{Introducing shopping research in ChatGPT}}, November~24, 2025
(accessed December~27, 2026).}
Time pressure can also give the agent an informational advantage~\cite{at}.
Even a seller with access to every conversation may have little time
to review each one while the buyer waits for a quote. We model the
agent's advantage as a private signal about the buyer's value.

\textbf{Alignment.}
How the agent uses this information depends on whose interests it
serves. In one treatment of his bargaining experiments,
Sukiasyan~\cite{suk} instructs AI agents to maximize their own
clients' payoffs. When the agents can exchange messages, seven of
the eight models he tests behave as if they also place substantial
weight on the other party's payoff. Adapting his formulation to our
setting, we let the seller's agent maximize expected profit plus
$\beta$ times expected buyer surplus, where $0\leq\beta<1$.
On a sale that would have gone through at full price, a one-dollar
discount reduces the seller's profit by one dollar and the agent's
payoff by $1-\beta$.

\textbf{Delegated pricing.}
Lo et al.~\cite{lo} document how firms limit the discounts their
salespeople can offer without approval. Buddify gives online retailers
a similar option. Its AI agent tailors discounts to a shopper's
behavior and purchase intent, subject to a cap set by the
retailer.\footnote{%
See Buddify, \href{https://buddify.app/help/articles/16770077-buddy-ai-conversion-agent-faq}{%
\emph{Agentic Commerce Conversion Agent -- FAQ}}, updated September~1,
2026. Buddify also lets retailers review conversations. See
\href{https://buddify.app/help/articles/16389834-can-we-review-conversations-handled-by-buddy-ai}{%
\emph{Can we review conversations handled by Agentic Commerce?}}
(both pages accessed December~27, 2026).}
For a given list price, a cap on the discount sets a \emph{price
floor}. The simplicity of a floor is especially appealing to a seller
who delegates to save time. She sets a single number before the agent
observes its signal. The agent can then personalize the price without
seeking further approval.

We study an upgrade that gives the agent an additional signal about
the buyer's value while leaving $\beta$ unchanged. At any given floor,
the agent can always ignore the new signal and follow its old pricing
rule~\cite{blackwell}. With a fully aligned agent ($\beta=0$), this
guarantees that the seller's expected profit cannot fall. When
$\beta>0$, the same argument protects the agent's expected payoff,
which can rise even as profit falls. \emph{How much of the gain over
uniform pricing can the seller lose, even if she knows both information
structures and can reset the floor?} A recurring theme in the literature on delegation and pricing is the relationship between simplicity
and performance~\cite{alonso08,lo,wang2025}. In our setting, this raises a further question: \emph{How much of this risk stems from the simplicity of the delegation rule?}
\subsection{Our results}

\textbf{Safe to adopt.}
The seller can secure the expected profit from any uniform price
simply by setting that price as the floor (Lemma~\ref{lem:profit}).
Since charging more weakly reduces buyer surplus, the agent will
do so only if, conditional on its signal, the higher price yields
at least as much expected profit as the floor. In particular, the
seller can guarantee at least $M$, the maximum expected profit
under uniform pricing.

\textbf{Risky to upgrade.}
Suppose the seller already earns more than $M$ through
personalization. If she could condition the floor on the agent's
original signal, she could set it equal to the original quote for
each signal realization. The same argument would then protect her
entire initial profit. With a single floor, however, preventing
a new discount may also rule out a discount the seller would
like to keep.\footnote{%
Holmstr\"om~\cite[Example~2.6]{holmstrom77} gives an early example
in which a better-informed agent hurts the principal even after
the principal optimally revises the set of allowable actions.
For a related result on AI alignment, see Gans and
Holden~\cite[Proposition~2(c)]{gh}.}

Our main result quantifies how much the seller can lose.
Fix any finite distribution of positive net values with mean $G$
and any $\beta\in(0,1)$. For every $s\in[M,G]$, consider all
initial information structures yielding optimal profit $s$ and
all their refinements. Theorem~\ref{thm:upgrade} shows that,
after the seller reoptimizes the floor, the supremum of the
profit loss is
\[
    \min\left\{s-M,\frac{\beta}{1-\beta}(G-s)\right\}.
\]

To interpret this bound, observe that an agent who knows the
buyer's exact value charges that value at a zero floor. Indeed,
as long as trade occurs, each additional dollar charged increases
the agent's payoff by $1-\beta>0$. Thus, $G-M$ is the largest
possible gain from personalization. The seller can lose
arbitrarily close to her entire gain if and only if she has
captured at most a fraction $\beta$ of this amount. Beyond this
threshold, the higher her initial profit, the smaller her
worst-case loss.

The supremum remains unchanged even when every posterior
moves arbitrarily little in total variation. The key is to
construct posteriors at which the agent is indifferent between
prices that yield very different profits for the seller.
A slight perturbation in either direction can then determine
which price the agent strictly prefers.

Corollary~\ref{cor:quotes} shows that two agents with the
same $\beta$ can generate identical distributions of quotes
and purchases at every price floor before an upgrade. Yet
following the same upgrade, the seller's loss can be zero
with one agent and arbitrarily close to the bound with the
other.

\textbf{A stress test.}
What can the seller guarantee if she knows the initial
information structure but has only limited information about
the upgrade? Suppose she knows that new evidence leaves the
odds of any higher value relative to any lower value at least
$\rho$ times as high as before. The seller simulates the
original agent with the weight on buyer surplus increased
from $\beta$ to $1-\rho(1-\beta)$ and chooses a floor that
maximizes her simulated profit. Theorem~\ref{thm:stress}
shows that this floor guarantees at least the optimal
simulated profit under every such upgrade. No smaller weight
provides this guarantee in general.

\textbf{Robustness through price menus.}
How much of the risk in Theorem~\ref{thm:upgrade} comes from
restricting the seller to a single price floor? Suppose the
seller can replace the floor with a finite menu of prices
after the upgrade. Theorem~\ref{thm:menus} shows that, knowing
only that each posterior moves by at most $\delta$ in total
variation, the seller can limit the profit loss to
$O(\sqrt{\delta})$. The idea is to discourage the agent from
offering discounts by making them slightly larger. The seller
starts with the support prices at or above the original floor
and lowers them slightly, with larger reductions at lower
prices. This makes discounts less attractive to the agent
while preserving the purchase decision at each price.
The rate is sharp even for a three-point prior.

\textbf{When do both sides lose?}
One might expect the buyer to gain when the seller loses.
Indeed, Proposition~1 shows that as long as the original
quotes remain feasible under the new floor almost surely,
a loss of $d>0$ in expected profit implies a gain of at
least $d/\beta$ in expected buyer surplus. Yet the seller's
optimal response to an upgrade can leave both sides worse
off. 
\subsection{Related literature}\label{sec:related}

Bergemann, Brooks, and Morris~\cite{bbm} characterize the surplus
pairs attainable through market segmentation. Our sharpness proof
starts from their equal-revenue decomposition. We then construct
and perturb posteriors at which the agent is indifferent across
prices that yield different profits. Munagala, Shen, and Xu~\cite{msx}
study how price restrictions interact with segmentation.
Vairo~\cite{vairo} allows a regulator to choose both segmentation
and the set of permissible prices.\footnote{For the link between
deterministic delegation and monotone partitional persuasion,
see Kolotilin and Zapechelnyuk~\cite{kz25}.}
Here the seller takes the information upgrade as given.
Farboodi, Haghpanah, and Shourideh~\cite{fhs} bound the effect of
finer information on weighted surplus under profit maximization.
We bound the seller's profit loss when the agent maximizes weighted
surplus and the seller reoptimizes a common floor.

Sukiasyan~\cite{suk} studies how an AI agent's social preferences
affect what its principal discloses. In a model with network effects,
Xiong and Yang~\cite{xiongyang} show how a firm can commit to lower
prices by giving its manager a stake in consumer surplus.
Other work studies delegation when the AI's preferences are
unknown~\cite{fudenbergliang,bkmcontrol}. Here the seller knows
$\beta$, which remains fixed as the agent learns more about the
buyer. Gans and Holden~\cite{gh} show that new evidence can harm
the principal even when the AI is aligned over the original range
of beliefs. In Corollary~\ref{cor:quotes}, two agents with the same
$\beta$ generate identical distributions of quotes and purchases at
every floor. Differences in their private information alone can
lead to sharply different losses from the same upgrade.
This comparison relates to work on predicting responses to new
signals from observed choices~\cite[Sec.~IV.B]{bbmcf}.

The sales force literature studies when and how firms should
delegate pricing to better-informed salespeople~\cite{lal,mishraprasad}.
In Atasu, Ciocan, and D\'esir~\cite{atasuetal}, contracts shape
both learning and pricing. In Lo et al.~\cite{lo}, the firm can
choose any price set before the salesperson learns about the
buyer, yet a floor suffices for optimal delegation.
Holmstr\"om~\cite[Example~2.6]{holmstrom77} gives an example in
which a better-informed agent hurts the principal even after
she optimally revises the delegation set. In Chi's
variation~\cite[Example~4.6]{chi}, full delegation remains optimal
at both stages, yet the principal's payoff falls.
In a model with binary states, actions, and signals,
Xu~\cite[Proposition~4]{xu} shows that a better-informed agent
cannot hurt a principal who can choose whether to delegate.

Alonso and Matouschek~\cite{alonso08} and Amador and
Bagwell~\cite{ab13} give conditions under which interval
delegation is optimal. Alonso, Gan, and Hu~\cite{agh26} show
that under rich uncertainty about the agent's preferences,
allowing all intermediate actions weakly improves the principal's
worst-case payoff. Here the seller knows the agent's preferences.
When each posterior moves by at most $\delta$ in total variation,
a finite menu guarantees at least $s-O(\sqrt{\delta})$, where $s$
is the seller's pre-upgrade profit under an optimal floor.
Reoptimizing the floor alone can leave a loss bounded away
from zero as $\delta\to 0$. As in Madar\'asz and
Prat~\cite[Lemma~1]{mp17}, the proof of the upper bound balances
the cost of adjusting prices against the potential loss from
a change in the agent's choice.\footnote{For a related
discounting argument due to Nisan, see Gonczarowski and
Weinberg~\cite[Theorem~6.1]{gw21}.}

%% file: sections/model.tex
\Needspace{0.22\textheight}
\section{Delegated pricing}\label{sec:model}
We first introduce the model and establish a basic profit guarantee for the seller. By setting a single price floor, the seller can always earn at least as much as under optimal uniform pricing. We then present a running example in which giving the agent more information erases all gains from personalization, even after the seller reoptimizes the price floor.
\subsection{The Model}\label{subsec:the-model}

A seller delegates the pricing of a single item to an AI agent. We normalize
the seller's cost to zero. The buyer's private valuation $V$ is drawn
from a common prior $F$ with finite support $0<v_1<\cdots<v_n$.

\textbf{Timing.}
The seller commits to a single price floor $r\in[0,v_n]$. The agent privately
observes a signal $Z$ about $V$ and quotes a price $p\in[r,v_n]$. The buyer
purchases if and only if $V\geq p$.

For ease of exposition, we assume that the signal $Z$ takes finitely many values. Its conditional distribution given
$V$, which we call the agent's information structure or experiment, is the
same at every price floor. Write
\[
  P_Z=\operatorname{Law}(V\mid Z)
\]
for the agent's posterior belief.

\textbf{Preferences.}
Given a posterior $P$, the seller's expected profit and the buyer's expected
surplus at price $p$ are, respectively,
\[
  R_P(p)=p\,P(V\geq p),
  \qquad C_P(p)=\mathbb E_P[(V-p)_+].
\]
The agent maximizes
\[
  \lambda R_P(p)+(1-\lambda)C_P(p),
\]
where $\lambda\in(1/2,1]$ measures its alignment with the seller.\footnote{%
Conditional on a sale, the agent's payoff is $(1-\lambda)V+(2\lambda-1)p$.
For $0<\lambda<1/2$, the agent quotes the floor whenever trade is possible.
At $\lambda=1/2$, the agent maximizes total surplus. Under the tie-breaking
rule below, it chooses the highest price that preserves all sales possible
at the floor. At a fixed floor, a refinement cannot lower this price. At $\lambda=1$, the agent maximizes
profit alone and can always ignore additional information. Thus, in all three cases, an information
upgrade cannot reduce the seller's expected profit at any fixed
price floor.}
Equivalently, the agent maximizes
\[
  R_P(p)+\beta C_P(p),
  \qquad \beta=\frac{1-\lambda}{\lambda}\in[0,1).
\]
For any $\beta\in [0,1)$, define
\[
  p_{\beta,r}(P)=\max\operatorname*{arg\,max}_{p\in[r,v_n]}
  \bigl\{R_P(p)+\beta C_P(p)\bigr\}.
\]
The agent breaks ties in favor of the highest price. Since buyer surplus
is nonincreasing in price, this rule maximizes the seller's expected profit
among all prices that are optimal for the agent. We say that an agent is \emph{fully aligned} if and only if
$\beta=0$ (equivalently, $\lambda=1$).

\textbf{Delegation.}
The seller knows the prior $F$ and the agent's preferences. The seller cannot
observe or verify the agent's private signal before pricing, intervene in
individual quotes, restrict the agent's use of information, or arrange side
payments. The price floor is the seller's only instrument.

For an experiment $Z$, define the seller's expected profit at floor $r$
and her optimal expected profit by
\[
  \Pi_\beta(Z,r)=\mathbb E\bigl[R_{P_Z}\bigl(p_{\beta,r}(P_Z)\bigr)\bigr],
  \qquad \Pi_\beta^*(Z)=\max_{r\in[0,v_n]}\Pi_\beta(Z,r).
\]

\textbf{Information upgrades.}
An upgrade replaces an experiment $X$ with a refinement $Y=(X,S)$, where
$S$ is an additional signal. An information upgrade may consist of several tests. A sequence of upgrades can itself be viewed as a single upgrade from the initial experiment to the final one.
To isolate the effect of
information, we hold $\beta$ fixed across
experiments. The seller may reset the price floor following an upgrade.

We distinguish between knowing an experiment and observing its realization.
A seller who knows the experiment knows the conditional distribution of the
signal given the buyer's valuation, but does not observe the signal itself.
We study both the benchmark in which the seller knows the old and new
experiments and settings in which the seller has only partial information
about them.

\subsection{The Uniform-Pricing Benchmark}
{
We begin by comparing the seller's profit under delegation with
what she could earn by setting a uniform price herself.}

Write
\[
    M=\max_{p\in[0,v_n]}R_F(p)
\]
for the maximum expected profit under uniform pricing and
\[
    G=\mathbb E_F[V]
\]
for the expected total surplus from always trading.

{A uniform price outside the support of $F$ can be raised to the
next support value without losing a sale. Our first observation
is that the seller can likewise restrict her choice of a price
floor to the support of $F$.}

\begin{lemma}[Equivalent price floors]\label{lem:floors}
Let $v_0=0$. For any posterior $P$ and any $\beta\in[0,1)$,
if $r\in(v_{i-1},v_i]$, then
\[
    p_{\beta,r}(P)=p_{\beta,v_i}(P).
\]
Moreover, $p_{\beta,0}(P)=p_{\beta,v_1}(P)$.
\end{lemma}

\begin{proof}
Raising any $p\in[r,v_i)$ to $v_i$ leaves demand unchanged
and increases the agent's objective by
\[
    (1-\beta)(v_i-p)P(V\geq v_i).
\]
This is positive if there is demand. Otherwise, all feasible
prices yield zero and the agent chooses $v_n$. The same
reasoning applies on $[0,v_1)$. Hence the highest maximizer
exists and only the $n$ support values need be considered
as floors.
\end{proof}

{A natural choice for the seller is to set an optimal uniform
price as the floor. The agent, however, remains free to charge
more and thereby risk losing a sale. Can this discretion reduce
the seller's expected profit? The answer is no. Since raising
the price cannot increase buyer surplus, the agent will do so
only if it weakly increases the seller's expected profit
conditional on the agent's signal. We formalize this observation in the following lemma.}

\begin{lemma}[Safe to adopt]\label{lem:profit}
For every experiment $Z$ and every price floor $r$,
\[
    R_F(r)\leq\Pi_\beta(Z,r)\leq G.
\]
In particular,
\[
    M\leq\Pi_\beta^*(Z)\leq G.
\]
\end{lemma}

\begin{proof}
Fix a price floor $r$ and a distribution $P$ on
$\{v_1,\ldots,v_n\}$, and let $p=p_{\beta,r}(P)$. Since quoting
$r$ is feasible, the optimality of $p$ implies
\[
    R_P(p)-R_P(r)
    \geq \beta\bigl[C_P(r)-C_P(p)\bigr]
    \geq 0,
\]
where the second inequality follows from $p\geq r$ and the
fact that $C_P(\cdot)$ is nonincreasing in price.

In particular, this inequality holds for every posterior
induced by $Z$.

Averaging over the signal yields
\[
    \Pi_\beta(Z,r)
    \geq\mathbb E[R_{P_Z}(r)]
    =R_F(r).
\]
Realized profit never exceeds $V$, which gives the upper
bound.
\end{proof}
{\normalfont
Both bounds are attained at the two extremes of the agent's
information.} Without information, optimal profit is $M$. With full
revelation and a price floor of zero, the agent's payoff
\[
    (1-\beta)p+\beta V
\]
increases up to $p=V$ and then drops to zero. The agent
therefore quotes $V$, yielding expected profit $G$.

%% file: sections/example.tex
\Needspace{0.22\textheight}

\subsection{A Running Example}

Lemma~\ref{lem:profit} guarantees that the seller can secure $M$
regardless of the agent's information structure. But can an information upgrade erase all gains from personalization even if the seller knows the information structure at every stage and reoptimizes the price floor for each upgrade? We illustrate this question through an example to
which we will return throughout the paper.

\refstepcounter{example}\label{ex:upgrades}
\textbf{Example \theexample.}
Suppose $V\in\{100,200\}$ and $\beta=1/2$. The agent initially
observes only the buyer's group $X\in\{A,B\}$. The joint
distribution of $X$ and $V$ is given by
\[
\begin{array}{c|cc}
    & V=100 & V=200 \\
\hline
    X=A & 0.12 & 0.08 \\
    X=B & 0.16 & 0.64
\end{array}
\]

The optimal uniform price is $200$, yielding $M=144$, and the
expected total surplus from always trading is $G=172$. The seller
knows the information structure at every stage and may reset
the price floor after each upgrade.

\textbf{The pricing rule.}
By Lemma~\ref{lem:floors}, it suffices to consider price floors
of $100$ and $200$. A floor of $200$ leaves the agent no
discretion and guarantees the seller $144$. We therefore focus
on the floor of $100$.

Given a posterior $P$, the agent quotes $200$ if and only if
\[
    200P(V=200)\geq 100+100\beta P(V=200),
\]
or equivalently,
\[
    \frac{P(V=200)}{P(V=100)}
    \geq\frac{1}{1-\beta}=2.
\]

The posterior odds are $2/3$ in group $A$ and $4$ in group $B$.
The agent therefore quotes $100$ in group $A$ and $200$ in
group $B$, yielding an expected profit of
\[
    100\cdot0.20+200\cdot0.64=148.
\]
Delegation thus allows the seller to earn $4$ more than under
optimal uniform pricing.

\textbf{Two successive upgrades.}
The platform now offers two successive information upgrades,
each introducing a binary test in group $B$. The agent observes
the result of the first test $S_1$ following the first upgrade
and both test results $(S_1,S_2)$ following the second. The
agent receives no additional information in group $A$.

Within group $B$, the two tests are independent and identically
distributed conditional on $V$. Each test returns a negative
result with probability $3/4$ if $V=100$ and $1/2$ if $V=200$.

By Bayes' rule, a negative result multiplies the posterior odds
by $2/3$, while a positive result multiplies them by $2$.
Consider two consecutive negative results.
\[
    4
    \quad\xrightarrow{\text{negative}}\quad
    \frac{8}{3}
    \quad\xrightarrow{\text{negative}}\quad
    \frac{16}{9}.
\]

The first negative result leaves the odds above the cutoff of
$2$, while the second brings them below it. Thus, the first
upgrade leaves every quote unchanged. Following the second
upgrade, the agent offers a discount in group $B$ precisely
when both test results are negative.

\textbf{The seller's response.}
Should the seller continue to allow discounts after the
second upgrade?

At the original floor, the discount generates an additional
sale when $V=100$ but sacrifices revenue from a buyer willing
to pay the full price when $V=200$. The seller's expected
profit therefore falls to
\[
    148+100\left[
    0.16\left(\frac{3}{4}\right)^2
    -0.64\left(\frac{1}{2}\right)^2
    \right]=141.
\]

The following table summarizes the seller's expected profit
under each information structure.

\begin{center}
\renewcommand{\arraystretch}{1.2}
\begin{tabular}{lccc}
\toprule
$Z$ & $\Pi_\beta(Z,100)$ & $\Pi_\beta(Z,200)$
    & $\Pi_\beta^*(Z)$ \\
\midrule
$X$           & $\mathbf{148}$ & $144$          & $148$ \\
$(X,S_1)$     & $\mathbf{148}$ & $144$          & $148$ \\
$(X,S_1,S_2)$ & $141$          & $\mathbf{144}$ & $144$ \\
\bottomrule
\end{tabular}
\end{center}

The seller responds to the second upgrade by raising the floor
from $100$ to $200$. Doing so recovers $3$ of the $7$ lost at
the original floor. The remaining loss of $4$ erases the entire
gain from personalization. 

%% file: sections/loss.tex
\Needspace{0.22\textheight}

\Needspace{0.22\textheight}
\section{The Cost of an Information Upgrade}\label{sec:loss}

In Example~\ref{ex:upgrades}, the seller's optimal profit falls
from $148$ to $144$ following the second upgrade. By
Lemma~\ref{lem:profit}, this is the largest possible loss given
the seller's initial profit and the prior.

For a given prior and initial optimal profit, how much of the
seller's gain from personalization can an information upgrade
erase in the worst case? Does this worst-case loss shrink as
the maximum change in the agent's posterior tends to zero?

In this section, the seller knows both the old and new
information structures and optimally chooses the price floor
under each.

\subsection{A Sharp Bound on Profit Loss}

\textbf{Measuring information upgrades.}
Recall that an information upgrade replaces an experiment
$X$ with a refinement $Y=(X,S)$. The corresponding posterior
beliefs satisfy
\[
    \mathbb{E}[P_Y\mid X]=P_X,
    \qquad
    \mathbb{E}[P_X]=F,
\]
where expectations are taken coordinatewise. To measure the
size of an upgrade, we consider the largest change in the
agent's posterior belief across all signal realizations of
positive probability. Specifically, define
\[
    d_\infty(X,Y)
    =
    \max_{\Pr(X=x,Y=y)>0}
    \TV(P_{X=x},P_{Y=y}),
\]
where
\[
    \TV(P,Q)
    =
    \frac12\sum_{i=1}^{n}
    \left|P(V=v_i)-Q(V=v_i)\right|.
\]
Thus, a small value of $d_\infty(X,Y)$ requires the agent's
posterior to change only slightly even after a rare signal
realization.

We can now characterize the worst possible loss from an
information upgrade, conditional on the seller's initial
optimal profit.

\begin{theorem}[Worst-case loss at a given initial profit]
\label{thm:upgrade}
Fix the prior $F$ and the weight $\beta\in(0,1)$. For every
$s\in[M,G]$ and every $\delta>0$,
\begin{equation}\label{eq:upgrade-loss}
    \sup_{\substack{
        Y=(X,S),\ d_\infty(X,Y)\leq\delta\\
        \Pi_\beta^*(X)=s
    }}
    \left[\Pi_\beta^*(X)-\Pi_\beta^*(Y)\right]
    =
    \min\left\{
        s-M,\frac{\beta}{1-\beta}(G-s)
    \right\}.
\end{equation}
The supremum ranges over finite experiments of arbitrary size.
The initial experiment $X$ may vary with $\delta$.
\end{theorem}

\textbf{Interpreting the bound.}
The two terms in \eqref{eq:upgrade-loss} capture different
constraints on the seller's loss. The first, $s-M$, is the
gain from personalization that the seller has already secured.
The second depends on $G-s$, the portion of the potential
total surplus that the seller has yet to capture.

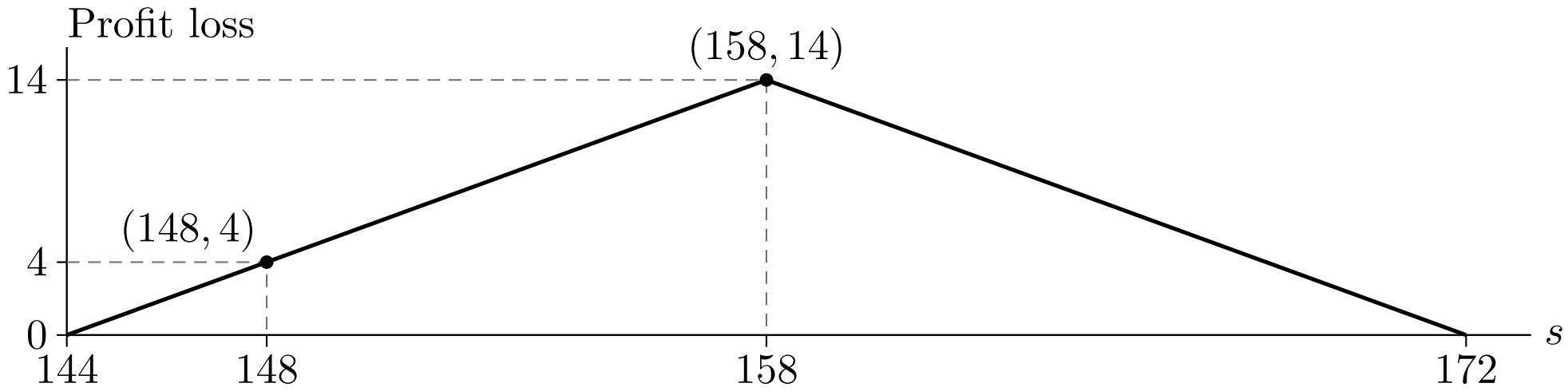
\begin{figure}[ht]
\centering
\begin{tikzpicture}[x=0.414cm,y=0.151cm,font=\small]
    \draw[line width=0.45pt] (0,15.8) -- (0,0) -- (29.3,0);
    \draw[densely dashed,thin,black!55]
        (0,4)--(4,4)--(4,0)
        (0,14)--(14,14)--(14,0);
    \draw[line width=0.95pt] (0,0)--(14,14)--(28,0);

    \foreach \x/\val in {0/144,4/148,14/158,28/172}{
        \draw (\x,0)--++(0,-0.65)
            node[below,inner sep=2pt] {$\val$};
    }

    \foreach \y in {0,4,14}{
        \draw (0,\y)--++(-0.2,0)
            node[left,inner sep=2pt] {$\y$};
    }

    \fill (4,4) circle[radius=1.6pt]
        node[above left,inner sep=2.2pt] {$(148,4)$};
    \fill (14,14) circle[radius=1.6pt]
        node[above,inner sep=2.2pt] {$(158,14)$};

    \node[anchor=south west,inner sep=0pt]
        at (0,16.3) {Profit loss};
    \node[anchor=west,inner sep=0pt]
        at (29.55,0) {$s$};
\end{tikzpicture}
\caption{Worst-case profit loss for the prior in
Example~\ref{ex:upgrades}
($M=144$, $G=172$, $\beta=1/2$).
The example attains the bound of $4$ at $s=148$.
The curve peaks at $(158,14)$.}
\label{fig:loss}
\end{figure}

As illustrated in Figure~\ref{fig:loss}, the worst-case loss
increases with the initial profit up to
\[
    s_\star=M+\beta(G-M),
\]
and decreases thereafter. Its maximum is $\beta(G-M)$.

For $s\leq s_\star$, an information upgrade can erase
arbitrarily close to the entire gain from personalization.
For $s>s_\star$, the seller necessarily retains part of
this gain.

\textbf{Example~\ref{ex:upgrades} continued.}
Recall that $M=144$, $G=172$, and $\beta=1/2$. The seller's
initial optimal profit is $148$, so the bound in
\eqref{eq:upgrade-loss} is
\[
    \min\{148-144,172-148\}=4.
\]
The two successive upgrades attain the bound.

\Needspace{0.22\textheight}
\subsection{Proof of the Upper Bound}\label{sec:upper}

Fix an experiment $X$ and a refinement $Y=(X,S)$, and let
$s=\Pi_\beta^*(X)$. By Lemma~\ref{lem:profit}, the seller
can guarantee $M$ after the upgrade by setting the floor
at an optimal uniform price. Hence,
\[
    s-\Pi_\beta^*(Y)\leq s-M.
\]

For the second bound, we compare the actual agent with
a fully aligned agent who observes the same signal.
We first show that for every experiment $Z$,
\begin{equation}\label{eq:aligned-comparison}
\begin{aligned}
    \Pi_\beta^*(Z)
    &\leq \Pi_0^*(Z)\\
    &\leq (1-\beta)\Pi_\beta^*(Z)+\beta G.
\end{aligned}
\end{equation}

\textbf{Profit at a given posterior.}
A zero floor allows the fully aligned agent to maximize
profit at each posterior. No choice of floor can induce
the actual agent to earn more for the seller at that
posterior. This proves the first inequality in
\eqref{eq:aligned-comparison}.

To establish the second inequality, fix a posterior $P$
and write
\[
    p_0=p_{0,0}(P),
    \qquad
    p_\beta=p_{\beta,0}(P).
\]
Both agents face a zero floor. At any price $p$, expected
total surplus satisfies
\[
    R_P(p)+C_P(p)
    =\mathbb{E}_P\!\left[V\mathbf{1}_{\{V\geq p\}}\right]
    \leq\mathbb{E}_P[V].
\]
Since buyer surplus is nonnegative and $p_\beta$ is
optimal for the actual agent, we have
\[
\begin{aligned}
    R_P(p_0)
    &\leq R_P(p_0)+\beta C_P(p_0)\\
    &\leq R_P(p_\beta)+\beta C_P(p_\beta)\\
    &=(1-\beta)R_P(p_\beta)
      +\beta\bigl[R_P(p_\beta)+C_P(p_\beta)\bigr]\\
    &\leq (1-\beta)R_P(p_\beta)
      +\beta\,\mathbb{E}_P[V].
\end{aligned}
\]

Relative to the fully aligned agent's quote, the actual
agent is willing to forgo one dollar of expected profit
only if doing so increases expected total surplus by at
least $(1-\beta)/\beta$ dollars.

\textbf{Averaging over the signal.}
Applying the preceding inequality to each posterior
induced by $Z$ and taking expectations yields
\[
\begin{aligned}
    \Pi_0^*(Z)
    &=\Pi_0(Z,0)\\
    &\leq (1-\beta)\Pi_\beta(Z,0)+\beta G\\
    &\leq (1-\beta)\Pi_\beta^*(Z)+\beta G,
\end{aligned}
\]
where we use $\mathbb{E}[\mathbb{E}_{P_Z}[V]]=G$.
This establishes \eqref{eq:aligned-comparison}.

\textbf{Comparing the experiments.}
A fully aligned agent can always ignore the additional
signal $S$ and follow its original pricing rule. Hence,
$\Pi_0^*(X)\leq\Pi_0^*(Y)$. Combining this observation
with \eqref{eq:aligned-comparison} gives
\[
\begin{aligned}
    s=\Pi_\beta^*(X)
    &\leq \Pi_0^*(X)\\
    &\leq \Pi_0^*(Y)\\
    &\leq (1-\beta)\Pi_\beta^*(Y)+\beta G.
\end{aligned}
\]
Rearranging yields
\[
    s-\Pi_\beta^*(Y)
    \leq \frac{\beta}{1-\beta}(G-s).
\]
Together with the guarantee of $M$, this proves the
upper bound in \eqref{eq:upgrade-loss} for every
refinement.\hfill$\square$

%% file: sections/tightness.tex
\Needspace{0.22\textheight}
\subsection{Tightness of the Bound}\label{sec:tightness}
Having established the upper bound in
\eqref{eq:upgrade-loss}, we now show that it is sharp.

\textbf{Proof strategy.}
Fix $\beta\in(0,1)$. As Figure~\ref{fig:loss} illustrates,
the graph of the bound in \eqref{eq:upgrade-loss} consists
of two line segments meeting at the peak
\[
    (s_\star,s_\star-M),
    \qquad
    s_\star=M+\beta(G-M).
\]
The main challenge is to construct a sequence of information
upgrades that approaches this peak while inducing arbitrarily
small changes in every posterior. Once we have such a
construction, we can recover both sides of the bound by
mixing experiments.

To approach the peak, we exploit the extremal market
decomposition of Bergemann, Brooks, and
Morris~\cite[Lemma~1]{bbm}.
We call a distribution $P$ \emph{equal-revenue} if
$R_P(p)$ is constant over all prices in its support.
Their result implies that any prior can be decomposed into
a finite mixture of equal-revenue distributions whose
supports all contain a common optimal uniform price for
the prior.

This decomposition allows us to construct the desired
experiments separately in each submarket. Since the seller
must set a single price floor across all submarkets, we
ensure that a zero floor is optimal in every submarket
before the upgrade.

\begin{lemma}[Approaching the peak]\label{lem:peak}
For every equal-revenue prior $D$, there exist finite
experiments $X_h$ and refinements $Y_h$ such that,
as $h\downarrow0$,
\begin{equation}\label{eq:peak}
\begin{aligned}
    \Pi_\beta(X_h,0)=\Pi_\beta^*(X_h)
    &\longrightarrow s_\star,\\
    \Pi_\beta^*(Y_h)
    &\longrightarrow M,\\
    d_\infty(X_h,Y_h)
    &\longrightarrow 0.
\end{aligned}
\end{equation}
\end{lemma}

Note that Theorem~\ref{thm:upgrade} requires the seller's
initial optimal profit to equal $s$ exactly. Even for
$s=s_\star$, Lemma~\ref{lem:peak} only guarantees
convergence to the desired initial profit. The following
lemma shows how to match any prescribed initial profit
by mixing experiments.

\begin{lemma}[Matching the initial profit]\label{lem:mixing}
Let $F$ be any prior for which \eqref{eq:peak} holds.
Then, for every $s\in[M,G]$, there exist finite experiments
$\widetilde X_h$ and refinements $\widetilde Y_h$ such that
\[
    \Pi_\beta^*(\widetilde X_h)=s
    \quad\text{for every }h,
    \qquad
    d_\infty(\widetilde X_h,\widetilde Y_h)
    \longrightarrow 0
\]
as $h\downarrow0$, and
\[
    \liminf_{h\downarrow0}
    \left[s-\Pi_\beta^*(\widetilde Y_h)\right]
    \geq
    \min\left\{
        s-M,\frac{\beta}{1-\beta}(G-s)
    \right\}.
\]
\end{lemma}

We defer the proof of Lemma~\ref{lem:mixing} to
Appendix~\ref{app:mixing}. Before turning to the
construction underlying Lemma~\ref{lem:peak}, we show
how the two lemmas together establish the tightness
of our bound.

\begin{proof}[Proof of tightness given Lemmas~\ref{lem:peak}
and~\ref{lem:mixing}]
If $M=G$, the claim follows immediately from
Lemma~\ref{lem:profit}. Henceforth, suppose $M<G$.

Fix an optimal uniform price $p^*$ for $F$. By the
decomposition described above, we can write
\[
    F=\sum_d\mu_dD_d,
\]
where each $D_d$ is an equal-revenue distribution whose
support contains $p^*$. Let $M_d$ and $G_d$ denote the
optimal uniform profit and the mean under $D_d$,
respectively. Since $p^*$ is optimal in every submarket,
\[
    \sum_d\mu_d M_d
    =\sum_d\mu_d R_{D_d}(p^*)
    =R_F(p^*)=M.
\]
Moreover, $\sum_d\mu_d G_d=G$ by the law of total
expectation.

Apply Lemma~\ref{lem:peak} separately to each submarket
$d$, and denote the resulting experiments by $X_{d,h}$
and $Y_{d,h}$. The agent privately observes the submarket
$d$ together with $X_{d,h}$ before the upgrade and
$Y_{d,h}$ after the upgrade. Denote the resulting signals
by $\widehat X_h$ and $\widehat Y_h$, respectively.
Since there are finitely many submarkets,
\[
    d_\infty(\widehat X_h,\widehat Y_h)
    \longrightarrow 0.
\]

With a common price floor, the seller earns at most the
weighted average of the submarket optima. Before the
upgrade, equality holds because a zero floor is optimal
in every submarket. Hence, by Lemmas~\ref{lem:profit}
and~\ref{lem:peak},
\[
\begin{aligned}
    \Pi_\beta(\widehat X_h,0)=\Pi_\beta^*(\widehat X_h)
    &=\sum_d\mu_d\Pi_\beta^*(X_{d,h})
    \longrightarrow (1-\beta)M+\beta G=s_\star,\\
    M\leq\Pi_\beta^*(\widehat Y_h)
    &\leq\sum_d\mu_d\Pi_\beta^*(Y_{d,h})
    \longrightarrow M.
\end{aligned}
\]

We have thus established \eqref{eq:peak} for an arbitrary
prior. By Lemma~\ref{lem:mixing}, for every $s\in[M,G]$
and every $\delta,\varepsilon>0$, all sufficiently small
$h$ satisfy
\[
    \Pi_\beta^*(\widetilde X_h)=s,
    \qquad
    d_\infty(\widetilde X_h,\widetilde Y_h)\leq\delta,
\]
and
\[
    s-\Pi_\beta^*(\widetilde Y_h)
    \geq
    \min\left\{
        s-M,\frac{\beta}{1-\beta}(G-s)
    \right\}-\varepsilon.
\]
This proves the reverse inequality in
\eqref{eq:upgrade-loss}.
\end{proof}

To see the intuition behind Lemma~\ref{lem:peak}, let
$z_1<\cdots<z_m$ be the support of $D$, so that $z_1=M$.
Consider a posterior $P$ with support $\{z_1,\ldots,z_j\}$.
At $z_1$, trade occurs with certainty, whereas at $z_j$,
buyer surplus is zero. If the agent is indifferent between
these two prices, then
\[
\begin{aligned}
    R_P(z_j)
    &=R_P(z_1)+\beta C_P(z_1)\\
    &=(1-\beta)M+\beta\mathbb E_P[V].
\end{aligned}
\]

This suggests decomposing $D$ into posteriors of this
form. If the agent quotes the highest support price in
each group, averaging the above identity yields precisely
$s_\star=(1-\beta)M+\beta G$.

What if the agent instead quotes the lowest feasible
support price? Since each posterior support is an initial
segment of the support of $D$, at any given floor this
price is the same across all groups in which trade is
feasible. The seller would therefore earn at most $M$,
even after reoptimizing the floor.

The key to our construction is to make the agent
indifferent across \emph{all} support prices within each
group. Small perturbations can then induce the agent to
strictly prefer the highest support price before the
upgrade and, with probability approaching one, the lowest
feasible support price afterward.

\begin{proof}[Proof of Lemma~\ref{lem:peak}]
\leavevmode\par

\textbf{Step 1. Indifference across prices.}
For each $j=1,\ldots,m$, we seek a posterior $Q_j$
with support $\{z_1,\ldots,z_j\}$ under which the agent
is indifferent across all support prices.

Fix $j$ and write $T_i=Q_j(V\geq z_i)$ for $i\leq j$.
Raising the price from $z_i$ to $z_{i+1}$ reduces
expected buyer surplus by $(z_{i+1}-z_i)T_{i+1}$.
Indifference therefore requires
\[
    z_{i+1}T_{i+1}-z_iT_i
    =\beta(z_{i+1}-z_i)T_{i+1},
    \qquad i<j.
\]

Since $T_1=1$, the resulting recursion is independent
of $j$. We can thus define all $Q_j$ using a common
sequence of tail probabilities,
\[
    T_1=1,\qquad
    T_{i+1}
    =\frac{z_iT_i}
    {z_i+(1-\beta)(z_{i+1}-z_i)},
    \qquad i<m.
\]
Since $0<\beta<1$, we have $1=T_1>\cdots>T_m>0$,
so each $Q_j$ is well defined. By construction,
$R_{Q_j}+\beta C_{Q_j}$ is constant on the support
of $Q_j$, whereas $R_{Q_j}$ is strictly increasing
there.

It remains to show that these posteriors can be
combined to recover $D$. Since only groups $j\geq i$
contribute to demand at $z_i$, each with probability
$T_i$, matching the tails of $D$ requires
\[
    T_i\sum_{j=i}^m\alpha_j
    =D(V\geq z_i)
    =\frac{z_1}{z_i}.
\]

Accordingly, define the mixing weights by
\[
    \sum_{j=i}^m\alpha_j
    =\frac{z_1}{z_iT_i},
    \qquad 1\leq i\leq m.
\]
Since $z_iT_i$ is strictly increasing in $i$, these
sums start at one and decrease strictly to a positive
last term. Taking successive differences gives strictly
positive weights summing to one, with
\[
    D=\sum_{j=1}^m\alpha_jQ_j.
\]

\textbf{Step 2. Constructing the initial experiment.}
We now perturb each $Q_j$ slightly in favor of higher
values. For $0<h<1$, let
\[
    f_h(v)=1+h^2\frac{v}{v_n},
    \qquad
    Q_j^h(V=v)
    =
    \frac{f_h(v)^3Q_j(V=v)}
    {\mathbb E_{Q_j}[f_h(V)^3]}.
\]
The choice of the exponents will become clear in Step 3.

Since the original mixing weights are strictly positive
and the posteriors have nested supports, we can adjust
the mixing weights to preserve the prior. Specifically,
as shown in Appendix~\ref{app:prior}, for all sufficiently
small $h>0$, there exist strictly positive weights
$\alpha_j^h$ such that
\[
    D=\sum_{j=1}^m\alpha_j^h Q_j^h,
    \qquad
    \alpha_j^h\longrightarrow\alpha_j.
\]

Define the initial signal $X_h$ by
\[
    \Pr(V=v,X_h=j)=\alpha_j^h Q_j^h(V=v).
\]
Thus, observing $X_h=j$ induces the posterior $Q_j^h$.

To see how the perturbation affects pricing, consider
raising the price from $z_i$ to $z_{i+1}$, where $i<j$.
The resulting change in the agent's realized payoff is
\[
\begin{cases}
    -z_i,& V=z_i,\\
    (1-\beta)(z_{i+1}-z_i),& V\geq z_{i+1},\\
    0,& V<z_i.
\end{cases}
\]

Under $Q_j$, the gains and losses exactly offset in
expectation. Since every gain occurs at a higher value
than the loss, reweighting $Q_j$ by any strictly
increasing positive function makes the expected change
strictly positive. A strictly decreasing positive
function reverses the inequality.

In particular, since $f_h^3$ is strictly increasing,
the agent's expected payoff under $Q_j^h$ is strictly
increasing across support prices. Hence, whenever
$r\leq z_j$, the unique optimal quote is
\[
    p_{\beta,r}(Q_j^h)=z_j.
\]
A higher floor can only leave this quote unchanged or
preclude trade. Consequently, a zero floor is optimal
for the seller.

\textbf{Step 3. Designing the information upgrade.}
We now design an upgrade that reverses the agent's
preference for higher prices with probability approaching
one.

Let $Y_h=(X_h,S_1,S_2)$, where $S_1$ and $S_2$ are
binary tests that are independent conditional on $(V,X_h)$.
For $\ell=1,2$, let
\[
\begin{aligned}
    \Pr(S_\ell=-\mid V=v,X_h=j)
    &=\frac{1-h}{f_h(v)^2},\\
    \Pr(S_\ell=+\mid V=v,X_h=j)
    &=1-\frac{1-h}{f_h(v)^2}
    =:g_h(v).
\end{aligned}
\]

Recall that the initial posterior $Q_j^h$ is obtained
by reweighting $Q_j$ by $f_h^3$. Each negative test
result removes two powers of $f_h$. Thus, by Bayes' rule,
after two negative results the posterior is obtained
by reweighting $Q_j$ by
\[
    f_h(v)^3
    \left(\frac{1-h}{f_h(v)^2}\right)^2
    =\frac{(1-h)^2}{f_h(v)}.
\]
Since this weight is strictly decreasing in $v$, the
argument in Step 2 implies that the agent now strictly
prefers the lowest feasible support price whenever
trade is possible.

How likely are two negative results? Uniformly in $v$,
\[
    0\leq g_h(v)-h
    =(1-h)\left(1-\frac{1}{f_h(v)^2}\right)
    \leq 2h^2.
\]
Hence, the probability of at least one positive result
is at most $2(h+2h^2)$.

It remains to ensure that even rare positive results
induce only small changes in posterior beliefs. This is
where the choice of $h^2$ in the definition of $f_h$
matters. The preceding inequality implies that
$g_h(v)/h\to1$ uniformly in $v$. Thus, even a positive
result has a likelihood ratio approaching one across
any two values. As shown in Appendix~\ref{app:tv},
this implies
\[
    d_\infty(X_h,Y_h)\longrightarrow 0.
\]

\textbf{Step 4. Profit before and after the upgrade.}
Recall that under $Q_j$, the agent is indifferent between
$z_1=M$ and $z_j$. Hence,
\[
    R_{Q_j}(z_j)
    =(1-\beta)M+\beta\mathbb E_{Q_j}[V].
\]

Before the upgrade, a zero floor is optimal and the agent
quotes $z_j$ upon observing $X_h=j$. Since
$\alpha_j^h\to\alpha_j$ and $Q_j^h\to Q_j$, we obtain
\[
\begin{aligned}
    \Pi_\beta^*(X_h)
    &=\sum_j\alpha_j^h R_{Q_j^h}(z_j)\\
    &\longrightarrow\sum_j\alpha_j R_{Q_j}(z_j)\\
    &=(1-\beta)M+\beta G=s_\star,
\end{aligned}
\]
where the last line follows from $\sum_j\alpha_jQ_j=D$.

After the upgrade, we bound the seller's profit uniformly
over all price floors. Fix $r\leq z_m$ and let $z_k$ be
the lowest support price of $D$ weakly above $r$.
After two negative results, groups $j<k$ cannot trade,
while the agent quotes $z_k$ in every group $j\geq k$.
Since $V\geq z_k$ implies $X_h\geq k$, the contribution
of this event to expected profit is
\[
\begin{aligned}
    &z_k\Pr(V\geq z_k,S_1=-,S_2=-)\\
    &\qquad\leq z_kD(V\geq z_k)=M.
\end{aligned}
\]
If $r>z_m$, trade is impossible.

By Step 3, the probability of at least one positive
result is at most $2(h+2h^2)$, and each sale earns
at most $v_n$. Combining these observations with
Lemma~\ref{lem:profit} yields
\[
    M\leq\Pi_\beta^*(Y_h)
    \leq M+2v_n(h+2h^2)
    \longrightarrow M.
\]
Together with $d_\infty(X_h,Y_h)\to0$ from Step 3,
this establishes \eqref{eq:peak}.
\end{proof}

We note that Theorem~\ref{thm:upgrade} does not depend
on how the agent breaks ties. The upper bound uses only
optimality. For $M<s<G$, our construction approaches
the bound with a unique optimal quote for each agent
whenever trade is feasible, both before and after the
upgrade. Moreover, the actual and fully aligned agents
initially quote the same price at every floor and every
positive-probability realization of the initial signal.

In Lemma~\ref{lem:peak}, Steps~2 and~3 establish
uniqueness for the actual agent. Its initial quote $z_j$
uniquely maximizes profit under $Q_j$ by Step~1. Since
both the initial and refined posteriors converge to $Q_j$
on the same finite support, this strict optimality
persists at both stages for sufficiently small $h$.

The auxiliary experiments in Appendix~\ref{app:mixing}
share these properties, which are therefore preserved
under mixing. Thus, at every fixed floor, the fully
aligned agent agrees with the actual agent before the
upgrade and leaves its quote unchanged afterward.
Maximizing over the floor yields
\[
    \Pi_0^*(\widetilde Y_h)
    =\Pi_0^*(\widetilde X_h)
    =\Pi_\beta^*(\widetilde X_h)=s.
\]
These equalities also hold at both endpoints by
construction.

\Needspace{0.22\textheight}
\subsection{Identical Past Behavior, Different Upgrade Losses}
\label{sec:records}

Theorem~\ref{thm:upgrade} compares the seller's optimal
profit before and after an information upgrade. We now
compare two agents facing the same upgrade.

Suppose that the two agents place the same weight on
buyer surplus and induce the same joint distribution
of quotes and purchase decisions at every price floor.
The seller therefore earns the same expected profit
with either agent at every floor. How differently can
the two agents respond to the same additional information?

The two agents in the following construction differ
only in whether they have already observed the outcome
of a binary test. This earlier test leaves every quote
unchanged. Yet when both agents receive the outcome
of another, conditionally independent copy of the same
test, the seller may lose nothing with one agent and
nearly as much as Theorem~\ref{thm:upgrade} permits
with the other.

\begin{corollary}
\label{cor:quotes}
Fix $F$, $\beta\in(0,1)$, $s\in(M,G)$, and
$\delta,\varepsilon>0$. There exist a finite signal
$X_1$ and two binary tests $S_1,S_2$ such that,
conditional on $V$, all three are independent and
the tests are identically distributed.

Consider two agents placing the same weight $\beta$
on buyer surplus. Both initially observe $X_1$, while
Agent~2 additionally observes $S_1$. The upgrade gives
both agents the same realization of $S_2$. Their
information structures and the corresponding losses
in the seller's optimal profit are as follows.

\begin{center}
\normalfont
\renewcommand{\arraystretch}{1.15}
\begin{tabular}{@{}lccc@{}}
\toprule
& Initial signal & After the upgrade & Profit loss \\
\midrule
Agent~1 & $X_1$ & $Y_1=(X_1,S_2)$ & $0$ \\
Agent~2 & $X_2=(X_1,S_1)$ & $Y_2=(X_2,S_2)$ & $L^{\prime}$ \\
\bottomrule
\end{tabular}
\end{center}

Here
\[
    L^{\prime}=s-\Pi_\beta^*(Y_2)
    \geq
    \min\left\{s-M,\frac{\beta}{1-\beta}(G-s)\right\}
    -\varepsilon.
\]

At every price floor, the two agents initially quote
the same price to the same buyer almost surely.
Moreover,
\[
    \Pi_\beta^*(X_i)=s,
    \qquad
    d_\infty(X_i,Y_i)\leq\delta,
    \qquad i=1,2.
\]
\end{corollary}

\begin{proof}
Take $X_1=\widetilde X_h$ and the two tests from
Section~\ref{sec:tightness}, so that
$Y_2=\widetilde Y_h$. The common test mechanism
across all branches ensures the required conditional
independence and, by Appendix~\ref{app:tv},
$d_\infty(X_i,Y_i)\to0$ for both agents.

In Lemma~\ref{lem:peak}, the weights applied to $Q_j$
remain strictly increasing in $v$ after either test
alone, so the agent's quote is unchanged at every floor.
The same holds in the auxiliary experiments of
Appendix~\ref{app:mixing}. Thus, $X_1,X_2,Y_1$
induce identical quotes at every floor, and
Lemma~\ref{lem:mixing} gives the claimed profit
relations for sufficiently small $h$.
\end{proof}

%% file: sections/stress.tex
\Needspace{0.25\textheight}
\section{Rescue under Restricted Information Upgrades:
A Stress Test}
\label{sec:stress}
In Section~\ref{sec:loss}, the seller knows both the
initial and the upgraded information structures and
can therefore compute the optimal price floor and
the resulting profit for each upgrade.
Theorem~\ref{thm:upgrade} characterizes the largest
possible loss even when the seller can reoptimize
in this way.

Now fix the initial experiment $X$. Suppose the
seller knows $F$, $\beta$, and $X$, but knows only
that the upgrade belongs to a given class. Can the
seller choose a single price floor that provides a
profit guarantee across the entire class?

We consider a class of upgrades defined by a bound
on how much new evidence can reduce the relative
odds of higher values. For an upgrade $Y=(X,S)$,
write
\[
    K_x(u\mid v)=\Pr(S=u\mid V=v,X=x).
\]

The seller knows a bound $\rho\in(0,1]$ such that
\begin{equation}\label{eq:likelihood}
    K_x(u\mid v_j)\geq\rho K_x(u\mid v_i)
    \qquad\text{whenever }v_j>v_i.
\end{equation}
The bound applies to every positive-probability
realization $x$, every outcome $u$, and all such
pairs in the support of $P_{X=x}$. By Bayes' rule,
the odds of a higher value relative to a lower one
retain at least a fraction $\rho$ of their previous
level whenever the odds are defined.

New evidence may induce the agent to lower its quote
by making the buyer less likely to accept a higher
price. The idea of the stress test is to anticipate
this response by making the agent more reluctant to
raise its quote in the initial experiment. We do so
by weakening its incentive to charge a higher price
while holding its beliefs fixed.

How much should this incentive be weakened? Whenever
the buyer still purchases at the higher price, the
agent gains $1-\beta$ per dollar of the increase.
Since the relative odds of values at which the sale
is retained cannot fall below a fraction $\rho$ of
their previous level, we discount this gain by a
factor of $\rho$. This amounts to simulating the
initial experiment with weight
\[
    \beta_\rho=1-\rho(1-\beta).
\]

The following theorem shows that the seller can use
the simulated profit as a lower bound on the profit
after the upgrade, at every price floor.

\begin{theorem}\label{thm:stress}
Under \eqref{eq:likelihood}, for every price floor $r$,
\[
    \Pi_\beta(Y,r)\geq\Pi_{\beta_\rho}(X,r).
\]
In particular, any
\[
    r_\rho\in\operatorname*{arg\,max}_r
    \Pi_{\beta_\rho}(X,r)
\]
guarantees
\begin{equation}\label{eq:stress-guarantee}
    \Pi_\beta(Y,r_\rho)
    \geq\Pi_{\beta_\rho}^*(X).
\end{equation}

Moreover, for $\beta,\rho\in(0,1)$, the weight
$\beta_\rho$ is sharp. For every
$\beta'\in[\beta,\beta_\rho)$, there exist a
two-point prior $F$ and binary signals $X,S$
satisfying \eqref{eq:likelihood} such that
\[
    \Pi_{\beta'}^*(X)>\Pi_\beta^*(Y).
\]
\end{theorem}

\begin{proof}
Fix a price floor $r$ and a positive-probability
realization $(x,u)$ of $Y$. Write $P=P_{X=x}$ and
$Q_u=P_{Y=(x,u)}$, and let
\[
    p=p_{\beta_\rho,r}(P),
    \qquad
    p'_u=p_{\beta,r}(Q_u)
\]
denote the simulated and actual quotes, respectively.

\textbf{Comparing quotes.}
We first show that $p'_u\geq p$. Fix any $r\leq t<p$.
For an agent with weight $b$, raising the price from
$t$ to $p$ changes its payoff at value $v$ by
\[
    \Delta_b(v)=
    \begin{cases}
        0, & v<t,\\
        -t-b(v-t), & t\leq v<p,\\
        (1-b)(p-t), & v\geq p.
    \end{cases}
\]
By optimality of $p$ in the simulation,
\[
    \mathbb E_P[\Delta_{\beta_\rho}(V)]\geq0.
\]

Let $\kappa$ be the largest likelihood $K_x(u\mid v)$
among values in the support of $P$ for which the price
increase costs a sale, i.e., $t\leq v<p$.
Set $\kappa=0$ if there are no such values.

For $t\leq v<p$, we have $K_x(u\mid v)\leq\kappa$ and
\[
    \Delta_{\beta_\rho}(v)
    \leq\Delta_\beta(v)\leq0,
\]
since $\beta_\rho\geq\beta$. For $v\geq p$,
condition~\eqref{eq:likelihood} gives
$K_x(u\mid v)\geq\rho\kappa$, while
\[
    \Delta_{\beta_\rho}(v)
    =\rho\Delta_\beta(v)\geq0.
\]
Both payoff differences vanish below $t$.
Hence, for every $v$ in the support of $P$,
\[
    K_x(u\mid v)\Delta_\beta(v)
    \geq\kappa\Delta_{\beta_\rho}(v).
\]
By Bayes' rule,
\[
\begin{aligned}
    \mathbb E_{Q_u}[\Delta_\beta(V)]
    &=
    \frac{\mathbb E_P[K_x(u\mid V)\Delta_\beta(V)]}
    {\Pr(S=u\mid X=x)}\\
    &\geq
    \frac{\kappa\,\mathbb E_P[\Delta_{\beta_\rho}(V)]}
    {\Pr(S=u\mid X=x)}
    \geq0.
\end{aligned}
\]
Thus, under $Q_u$, the actual agent weakly prefers $p$
to every lower feasible price. Since the agent selects
the highest maximizer, $p'_u\geq p$.

\textbf{Comparing profits.}
A higher quote can cost the seller a sale. Here,
however, optimality of $p'_u$ and monotonicity of buyer
surplus imply
\[
    R_{Q_u}(p'_u)-R_{Q_u}(p)
    \geq\beta\bigl[C_{Q_u}(p)-C_{Q_u}(p'_u)\bigr]
    \geq0.
\]
Since the simulated quote $p$ depends only on $x$
for a fixed floor, averaging over $S$ gives
\[
\begin{aligned}
    &\sum_u\Pr(S=u\mid X=x)R_{Q_u}(p'_u)\\
    &\quad\geq\sum_u\Pr(S=u\mid X=x)R_{Q_u}(p)\\
    &\quad=p\Pr(V\geq p\mid X=x)\\
    &\quad=R_P(p).
\end{aligned}
\]
Averaging over $X$ yields
\[
    \Pi_\beta(Y,r)\geq\Pi_{\beta_\rho}(X,r).
\]
Taking $r=r_\rho$ gives \eqref{eq:stress-guarantee}.

\textbf{Sharpness.}
Fix $\beta,\rho\in(0,1)$ and
$\beta'\in[\beta,\beta_\rho)$.
The idea is to induce a discount in group $B$ that
the simulation with weight $\beta'$ fails to anticipate.
Raising the floor to prevent this discount costs the
seller a sale in group $A$.

With values $100$ and $200$ and a floor of $100$,
an agent with weight $b$ quotes $200$ precisely when
$(1-b)H\geq L$, where $L$ and $H$ are the respective
posterior probabilities. Choose $q$ such that
\[
    \max\left\{\frac{1}{1-\beta'},\frac{1}{\rho}\right\}
    <q<
    \frac{1}{\rho(1-\beta)}
    =\frac{1}{1-\beta_\rho}.
\]
The interval is nonempty since $\beta'<\beta_\rho$
and $\beta>0$.

Let $X$ identify the buyer's group. In the joint
distribution of $(X,V)$, the outcomes $(A,100)$
and $(B,100)$ each have probability $1/(2+q)$,
while $(B,200)$ has probability $q/(2+q)$.

The binary test $S$ is uninformative in $A$.
In $B$, a buyer with value $100$ always tests
negative, while a buyer with value $200$ tests
negative with probability $\rho$.
Thus, condition~\eqref{eq:likelihood} holds, with
equality for the negative result in $B$.

Since $q>1/(1-\beta')$, at a floor of $100$ the
simulated agent quotes $100$ in $A$ and $200$ in
$B$. Raising the floor loses the sale in $A$
without affecting the quote in $B$. Hence,
\[
    \Pi_{\beta'}^*(X)=\frac{100+200q}{2+q}.
\]

After the upgrade, a positive result in $B$ reveals
$V=200$. A negative result reduces the odds of the
high value from $q$ to $\rho q$, where
\[
    1<\rho q<\frac{1}{1-\beta}.
\]
Thus, the actual agent strictly prefers $100$, while
the seller strictly prefers $200$.

At a floor of $100$, the actual and simulated quotes
differ only after a negative result in $B$.
The resulting profit loss relative to the simulation is
\[
    200\frac{\rho q}{2+q}
    -100\frac{1+\rho q}{2+q}
    =\frac{100(\rho q-1)}{2+q}.
\]
Raising the floor to $200$ prevents the discount
but costs the seller $100/(2+q)$ in $A$.
These two floors exhaust the possibilities by
Lemma~\ref{lem:floors}. Hence,
\[
    \Pi_{\beta'}^*(X)-\Pi_\beta^*(Y)
    =\frac{100}{2+q}\min\{\rho q-1,1\}>0.
    \qedhere
\]
\end{proof}

\medskip
\noindent
\textbf{Example~\ref{ex:upgrades} revisited.}
Return to Example~\ref{ex:upgrades} and consider two
agents initially observing $X$ and $(X,S_1)$,
respectively. Both agents receive $S_2$ as the upgrade.
Their initial quotes agree at every floor, and the
seller earns an optimal profit of $148$ with either
agent.

In group $B$, the likelihood ratios for a negative
and a positive result are
$2/3\,\text{and}\,2,$
respectively. Conditional independence given $(V,X)$
leaves these ratios unchanged after either realization
of $S_1$. Since $S_2$ is uninformative in $A$, we may
take $\rho=2/3$ in both cases, giving
$
    \beta_\rho
    =2/3.
$

At a floor of $100$, the stress test raises the
minimum odds $H/L$ required to quote $200$ from $2$
to $3$. In group $B$, the odds are $4$ before
observing $S_1$, $8$ after a positive result, and
$8/3$ after a negative result. Only the last falls
between the two thresholds. Consequently, the first
agent's simulated profit remains $148$, while the
second's falls to $128$.

\begin{center}
\renewcommand{\arraystretch}{1.15}
\begin{tabular*}{0.96\linewidth}
    {@{\extracolsep{\fill}}lccccc@{}}
\toprule
& \multicolumn{2}{c}{Simulated profit}
& \multicolumn{2}{c}{Actual profit after $S_2$}
& \\
\cmidrule(lr){2-3}
\cmidrule(lr){4-5}
Initial signal
& $r=100$ & $r=200$
& $r=100$ & $r=200$
& $r_\rho$ \\
\midrule
$X$
& \textbf{148} & 144
& \textbf{148} & 144
& 100 \\
$(X,S_1)$
& 128 & \textbf{144}
& 141 & \textbf{144}
& 200 \\
\bottomrule
\end{tabular*}
\end{center}

Despite identical initial quotes, the stress test
recommends different floors for the two agents.
Both floors are optimal after the upgrade, and the
guarantee in~\eqref{eq:stress-guarantee} holds with
equality in both cases.

\textbf{Pointwise versus uniform convergence.}
Consider initial experiments $X$ for which the agent's
quote is uniquely optimal at every floor whenever trade
is feasible. As $\rho$ approaches one, the profit
guarantee in~\eqref{eq:stress-guarantee} converges
pointwise in $X$ to the initial optimal profit.
This convergence need not be uniform, even with
$F$ and $\beta$ fixed.

To see why pointwise convergence holds, fix $X$.
By Lemma~\ref{lem:floors}, only finitely many price
comparisons matter. Since the agent's payoff at each
price is continuous in its weight on buyer surplus,
a sufficiently small change in this weight leaves
every quote unchanged. In fact, there exists
$\rho_X<1$ such that
\[
    \Pi_{\beta_\rho}^*(X)=\Pi_\beta^*(X)
    \qquad\text{for all }\rho\in(\rho_X,1].
\]
The seller can therefore guarantee the initial optimal
profit by retaining an initially optimal floor.

To see why uniform convergence fails, consider the
sequence $(\widehat X_h,\widehat Y_h)$ constructed
in Section~\ref{sec:tightness}. The initial quotes
are strictly optimal whenever trade is feasible, yet
the agent approaches indifference between prices
that yield substantially different profits for the
seller. By Appendix~\ref{app:tv}, the likelihood ratios
converge uniformly to one, so \eqref{eq:likelihood}
holds with $\rho_h\to1$.

By Lemma~\ref{lem:profit} and Theorem~\ref{thm:stress},
\[
    M\leq
    \Pi_{\beta_{\rho_h}}^*(\widehat X_h)
    \leq
    \Pi_\beta^*(\widehat Y_h)
    \longrightarrow M.
\]
Since $\Pi_\beta^*(\widehat X_h)\to s_\star$, we obtain
\[
    \Pi_\beta^*(\widehat X_h)
    -\Pi_{\beta_{\rho_h}}^*(\widehat X_h)
    \longrightarrow\beta(G-M).
\]
Thus, for any nondegenerate prior and any
$\beta\in(0,1)$, the gap can remain bounded away
from zero even as $\rho$ approaches one.

%% file: sections/menus.tex
\section{Rescue with Richer Delegation Rules:
From Price Floors to Price Menus}
\label{sec:menus}

Theorem~1 shows that even an arbitrarily small information
upgrade can erase nearly all gains from personalization.
Can the seller protect these gains by changing the set of
prices the agent may quote?

Suppose the seller initially delegates pricing subject to a
price floor. Following the upgrade, the seller may replace
the floor with a finite menu of admissible prices.
The seller still cannot observe the agent's private signal
or intervene in individual quotes.

For a nonempty finite menu
$\mathcal D\subseteq[0,v_n]$, let
\[
    p_{\beta,\mathcal D}(P)
    =
    \max\arg\max_{p\in\mathcal D}
    \bigl\{R_P(p)+\beta C_P(p)\bigr\},
\]
and write
\[
    \Pi_\beta(Z,\mathcal D)
    =
    \mathbb{E}\left[
        R_{P_Z}\bigl(p_{\beta,\mathcal D}(P_Z)\bigr)
    \right].
\]

Suppose the seller knows only an upper bound $\delta$ on
the posterior change $d_\infty(X,Y)$ induced by the upgrade.
The following theorem shows that a simple price menu can
limit the seller's loss to $O(\sqrt{\delta})$, uniformly
over initial experiments.

\begin{theorem}[Robustness through price menus]
\label{thm:menus}
Fix a finite valuation support $0<v_1<\cdots<v_n$ and
$\beta\in(0,1)$. For every sufficiently small $\delta>0$
and every initial price floor $r$, there exists a menu
$\mathcal D$ of at most $n$ prices such that, for every
initial experiment $X$ and every refinement $Y$ satisfying
$d_\infty(X,Y)\leq\delta$,
\[
    \Pi_\beta(Y,\mathcal D)
    \geq
    \Pi_\beta(X,r)
    -
    v_n\sqrt{\frac{2\delta}{1-\beta}}.
\]
In particular, starting from an optimal price floor,
the seller can guarantee
\[
    \Pi_\beta(Y,\mathcal D)
    \geq
    \Pi_\beta^*(X)
    -
    v_n\sqrt{\frac{2\delta}{1-\beta}}.
\]

Moreover, the order $\sqrt{\delta}$ is sharp.
There exist a three-point prior $F$, a weight
$\beta\in(0,1)$, an initial profit $s\in(M,G)$, and
a constant $c>0$ such that, for every sufficiently small
$\delta>0$, there exist an experiment $X$ and a refinement
$Y$ with
\[
    \Pi_\beta^*(X)=s,
    \qquad
    d_\infty(X,Y)\leq\delta,
\]
for which
\[
    \Pi_\beta(Y,\mathcal D)
    \leq s-c\sqrt{\delta}
\]
for every finite price menu $\mathcal D$.
\end{theorem}

The menu in the upper bound requires no knowledge of
either experiment beyond the initial floor and the bound
on posterior changes. The lower bound applies even when
the seller knows both experiments and optimally designs
the menu after the upgrade.

\begin{proof}[Proof of the upper bound]
Restricting the agent to the support prices at or above the floor
would simply reproduce its original pricing rule.
The idea is to lower these prices slightly, with larger
reductions at lower prices. This makes discounts less
attractive to the agent while preserving the set of buyer
values at which each price leads to trade.

\textbf{Constructing the menu.}
Fix an initial floor $r$ and let
\[
    \epsilon=\sqrt{\frac{2\delta}{1-\beta}}.
\]
For each $v_i\geq r$, define
\[
    p_i=v_i-\epsilon(v_n-v_i),
\]
and offer the menu
\[
    \mathcal D=\{p_i:v_i\geq r\}.
\]
For sufficiently small $\delta$, every price reduction
is smaller than the minimum gap between consecutive
elements of $\{0,v_1,\ldots,v_n\}$.
Hence $p_i$ and $v_i$ induce the same purchase decision
at every valuation.

\textbf{Comparing profits.}
Fix a positive-probability realization of $Y=(X,S)$.
Write $P$ and $Q$ for the initial and refined posteriors,
respectively, and let $v_j$ and $p_i$ denote the
corresponding quotes under the original floor and the
new menu.

Write $U_P(p)=R_P(p)+\beta C_P(p)$ and let
$T_k=Q(V\geq v_k)$. Since the price adjustments
preserve demand,
\[
    U_Q(p_k)
    =
    U_Q(v_k)
    -(1-\beta)\epsilon(v_n-v_k)T_k.
\]

If $i\geq j$, optimality of $p_i$ and monotonicity
of buyer surplus imply
\[
    R_Q(p_i)
    \geq R_Q(p_j)
    \geq R_Q(v_j)-\epsilon v_n.
\]

Now suppose $i<j$. Since the agent prefers $p_i$ to
$p_j$ under $Q$,
\[
\begin{aligned}
    U_Q(v_i)-U_Q(v_j)
    &\geq
    (1-\beta)\epsilon
    \bigl[(v_n-v_i)T_i-(v_n-v_j)T_j\bigr]\\
    &\geq
    (1-\beta)\epsilon(v_j-v_i)T_j,
\end{aligned}
\]
where the second inequality uses $T_i\geq T_j$.

On the other hand, the realized payoff difference to
the agent between quoting $v_i$ and $v_j$ lies in
\[
    \bigl[-(1-\beta)(v_j-v_i),\,
    v_i+\beta(v_j-v_i)\bigr],
\]
an interval of length $v_j\leq v_n$.
Since $v_j$ was optimal under $P$ and
$d_{\mathrm{TV}}(P,Q)\leq\delta$,
\[
    U_Q(v_i)-U_Q(v_j)
    \leq
    U_P(v_i)-U_P(v_j)+v_n\delta
    \leq v_n\delta.
\]

Combining these inequalities gives
\[
    (v_j-v_i)T_j
    \leq
    \frac{v_n\delta}{(1-\beta)\epsilon}.
\]

Since $v_i-p_i<v_j-v_i$, the seller's conditional
profit loss satisfies
\[
\begin{aligned}
    R_Q(v_j)-R_Q(p_i)
    &\leq (v_j-p_i)T_j\\
    &\leq 2(v_j-v_i)T_j\\
    &\leq \frac{2v_n\delta}{(1-\beta)\epsilon}\\
    &=v_n\epsilon.
\end{aligned}
\]

Thus, in either case,
\[
    R_Q(p_i)\geq R_Q(v_j)-v_n\epsilon.
\]
Since the original quote depends only on $X$,
averaging over $Y$ yields
\[
    \Pi_\beta(Y,\mathcal D)
    \geq
    \Pi_\beta(X,r)-v_n\epsilon.
\]
Taking $r$ to be an initially optimal floor gives
the second claim.
\end{proof}

The upper bound relies on making lower prices less attractive
to the agent. The difficulty is that a price made available to
one group is also available to every other group. In the
following construction, preventing the agent from lowering
its quote in group $B$ requires the seller to sacrifice profit
in group $A$.

\begin{proof}[Proof of the lower bound]
Fix $\beta=2/3$ and consider the prior $F=(7,2,2)/11$
on $\{1,2,6\}$. Then $M=12/11$ and $G=23/11$.

\textbf{Constructing the experiments.}
Let $h=\sqrt{\delta/2}$. The initial signal $X$ reveals
the buyer's group. Its marginal distribution is
\[
    \Pr(X=A)=\Pr(X=B)=\frac1{11},
    \qquad
    \Pr(X=C)=\frac9{11}.
\]

In group $A$, the buyer's
value is $2$ with certainty. In group $B$,
\[
    P_B(V\geq 2)=5h,\qquad
    P_B(V=6\mid V\geq 2)=\frac{3+h}{5}.
\]
The prior determines the remaining posterior $P_C$, which
converges to $(6,1,2)/9$ as $h\to 0$ and is therefore well
defined for sufficiently small $h$.

The upgrade leaves groups $A$ and $C$ unchanged and splits
group $B$ into two equally likely outcomes $B_-$ and $B_+$.
Both preserve the probability $5h$ of $V\geq 2$, while
\[
\begin{aligned}
    P_{B_-}(V=6\mid V\geq 2)&=\frac{3-h}{5},\\
    P_{B_+}(V=6\mid V\geq 2)&=\frac{3+3h}{5}.
\end{aligned}
\]
The two posteriors average to $P_B$, and
\[
    d_\infty(X,Y)
    =5h\cdot\frac{2h}{5}
    =2h^2=\delta.
\]

\textbf{The initial optimum.}
Group $C$ makes it costly to allow prices at or below $1$.
Indeed, at the limiting posterior $P=(6,1,2)/9$,
\[
    U_P(0)=\frac{40}{27}
    >U_P(6)=\frac{36}{27}
    >U_P(2)=\frac{34}{27}.
\]
These strict inequalities persist for sufficiently small $h$.
Since the agent's payoff increases with price whenever demand
remains unchanged, allowing any price at or below $1$ induces
a quote at or below $1$ in group $C$.

In group $B$, both before and after the upgrade, any price
above $1$ yields conditional expected profit at most
$6\cdot 5h<1$. Thus, at either stage, allowing any price at or
below $1$ limits expected profit to $12/11$.

Among prices above $1$, the seller's preferred quotes at both
stages are $2$ in group $A$ and $6$ in groups $B$ and $C$,
since
\[
    6P(V=6)>2P(V\geq 2)
\]
for every posterior in groups $B$ and $C$.

To determine when the agent also prefers $6$, observe that
for any $1<q\leq 2$,
\[
    U_P(6)\geq U_P(q)
    \quad\Longleftrightarrow\quad
    q\leq 10P(V=6\mid V\geq 2)-4.
\]
The right-hand side equals $2+2h$ in group $B$ before the
upgrade. Hence a floor of $2$ induces all three of the
seller's preferred quotes, yielding
\[
    \Pi_\beta^*(X)
    =2\Pr(X=A)+6\Pr(V=6)
    =\frac{14}{11}=:s.
\]

\textbf{The loss after the upgrade.}
Following $B_-$, the cutoff above falls from $2+2h$ to
$2-2h$. Although the posterior changes by only $2h^2$ in
total variation, this change is concentrated within an event
of probability $5h$.

It remains to consider menus $\mathcal D\subseteq(1,6]$.
Since the original quotes still maximize the seller's
conditional profit among prices above $1$, a loss in one
group cannot be offset by a gain elsewhere.

If $\mathcal D\cap(2-2h,2]=\varnothing$, the seller earns at
most $2-2h$ in group $A$, incurring an expected profit loss
of at least
\[
    \frac{2h}{11}.
\]

Otherwise, following $B_-$, the agent strictly prefers some
available price in $(2-2h,2]$ to $6$, and hence to every
price above $2$. Since $\Pr(B_-)=1/22$, the resulting
expected profit loss is at least
\[
\begin{aligned}
    \frac{1}{22}\bigl[6(3h-h^2)-2(5h)\bigr]
    &=\frac{4h-3h^2}{11}\\
    &\geq\frac{2h}{11}.
\end{aligned}
\]

Consequently, every finite price menu satisfies
\[
    \Pi_\beta(Y,\mathcal D)
    \leq s-\frac{2h}{11}
    =s-\frac{\sqrt{2\delta}}{11}.
\]
\end{proof}

%% file: sections/welfare.tex
\section{When Do Both Sides Lose?}
\label{sec:buyers}

For a given sale, every dollar the seller gains from a higher
price is a dollar the buyer loses. When an information upgrade
reduces the seller's profit, does the buyer at least benefit?

At a fixed price floor, the answer is yes. More generally,
as long as all pre-upgrade quotes remain feasible under the
new floor, any loss in the seller's expected profit is more
than offset by an increase in the buyer's expected surplus.

Fix $0<\beta<1$, and let
\[
    \CS(Z,r)
    =\mathbb{E}\bigl[C_{P_Z}\bigl(p_{\beta,r}(P_Z)\bigr)\bigr]
\]
denote the buyer's expected surplus under experiment $Z$ and
price floor $r$.

\begin{proposition}
\label{prop:welfare}
Let $Y=(X,S)$ be a refinement of $X$, and let $r_X$ and $r_Y$
be the price floors before and after the upgrade, respectively.
Suppose that
\[
    p_{\beta,r_X}(P_X)\geq r_Y
    \qquad\textnormal{a.s.}
\]
If the seller's expected profit falls by $d>0$, then the buyer's
expected surplus rises by at least $d/\beta$, and expected total
surplus rises by at least $(1-\beta)d/\beta$.
\end{proposition}

\begin{proof}
The upgraded agent can ignore $S$ and quote $p_{\beta,r_X}(P_X)$,
which remains feasible by assumption. This reproduces the
original expected profit and buyer surplus. Hence, by optimality,
\[
\begin{aligned}
    &\Pi_\beta(Y,r_Y)+\beta\CS(Y,r_Y)\\
    &\qquad\geq
    \Pi_\beta(X,r_X)+\beta\CS(X,r_X).
\end{aligned}
\]
Rearranging gives
\[
    \CS(Y,r_Y)-\CS(X,r_X)
    \geq \frac{d}{\beta}.
\]
Subtracting the seller's loss $d$ gives the bound on expected
total surplus.
\end{proof}

For both sides to lose, the seller must therefore raise the
floor sufficiently to rule out a price that the agent previously
quoted with positive probability. Can it be optimal for the
seller to do so?

\medskip
\noindent
\textbf{Example~\ref{ex:upgrades} revisited.}
Consider the agent that already observes $(X,S_1)$ and now
receives $S_2$. Recall from Section~\ref{sec:stress} that the
stress test recommends raising the floor from $100$ to $200$,
which is also the seller's optimal response. The following
table separates the effect of the additional information from
that of the seller's response.

\begin{center}
\begin{tabular}{@{}lrrrr@{}}
\toprule
 & Floor & Seller profit & Buyer surplus & Total surplus \\
\midrule
Before the upgrade
    & $100$ & $148$ & $8$  & $156$ \\
After the upgrade, original floor
    & $100$ & $141$ & $24$ & $165$ \\
After the upgrade, optimal floor
    & $200$ & $144$ & $0$  & $144$ \\
\bottomrule
\end{tabular}
\end{center}

At the original floor, the upgrade reduces the seller's
expected profit by $7$. The buyer gains $16$, exceeding
the lower bound of $7/\beta=14$ in Proposition~\ref{prop:welfare}.
By raising the floor, the seller recovers $3$ of the $7$
units of lost profit while eliminating all $24$ units of
buyer surplus.

Relative to the original outcome, the seller loses $4$ and
the buyer loses $8$. The entire loss of $12$ in expected
total surplus comes from trade that no longer occurs when
$X=A$ and $V=100$.

Despite their conflicting interests over prices, the seller
and the buyer agree on one thing. Both would prefer to keep
the old agent.

%% file: references.tex
\section*{Acknowledgments}

I thank Mikayel Sukiasyan for a helpful conversation at NeurIPS.
\section*{Use of AI tools}
The results in this paper were obtained with the assistance
of ChatGPT. The author takes responsibility for the
statements and proofs in the paper.
\newpage
\phantomsection
\addcontentsline{toc}{section}{References}
\bibliographystyle{unsrt}
\bibliography{pricing}

%% file: sections/appendix.tex
\appendix

\section{Omitted Proofs for Section~\ref{sec:loss}}

\subsection{Proof of Lemma~\ref{lem:mixing}}
\label{app:mixing}

For $s=M$ and $s=G$, take an uninformative experiment
and full revelation, respectively, and add two independent
fair coin flips, both independent of $V$. Henceforth, fix
$M<s<G$.

\textbf{Mixing the experiments.}
Let $(\widehat X_h,\widehat Y_h)$ satisfy \eqref{eq:peak}
and write $s_h=\Pi_\beta^*(\widehat X_h)$. We construct
below two auxiliary pairs of experiments with optimal
profits $B_h\to M$ and $G$, respectively. In each pair,
a zero floor is optimal both before and after the upgrade,
the optimal profit remains unchanged, and posterior
changes vanish.

For sufficiently small $h$, we have
$B_h<\min\{s,s_h\}$ and $s_h<G$. Choose the auxiliary
pair with profit $a_h=B_h$ if $s\leq s_h$, and $a_h=G$
otherwise. Independently of $V$, select the original
pair with probability
\[
    \omega_h
    =\frac{s-a_h}{s_h-a_h}
    =\min\left\{
        \frac{s-B_h}{s_h-B_h},
        \frac{G-s}{G-s_h}
    \right\},
\]
and the chosen auxiliary pair otherwise.

The agent observes the selected branch and its signal
at each stage. The resulting experiments $\widetilde X_h$
and $\widetilde Y_h$ therefore satisfy
\[
    d_\infty(\widetilde X_h,\widetilde Y_h)
    \longrightarrow 0.
\]

Since the seller must choose a common floor and a zero
floor is optimal in both branches before the upgrade,
\[
\begin{aligned}
    \Pi_\beta^*(\widetilde X_h)
    &=\omega_hs_h+(1-\omega_h)a_h=s,\\
    \Pi_\beta^*(\widetilde Y_h)
    &\leq\omega_h\Pi_\beta^*(\widehat Y_h)
    +(1-\omega_h)a_h.
\end{aligned}
\]

Subtracting and using \eqref{eq:peak} yields
\[
\begin{aligned}
    &\liminf_{h\downarrow0}
    \bigl[s-\Pi_\beta^*(\widetilde Y_h)\bigr]\\
    &\quad\geq
    (s_\star-M)
    \min\left\{
        \frac{s-M}{s_\star-M},
        \frac{G-s}{G-s_\star}
    \right\}\\
    &\quad=
    \min\left\{
        s-M,\frac{\beta}{1-\beta}(G-s)
    \right\}.
\end{aligned}
\]

\textbf{Constructing the auxiliary experiments.}
For Lemma~\ref{lem:mixing} alone, we could attain $B_h=M$
by revealing the equal-revenue submarket $d$ and adding
uninformative tests. However, at a zero floor, the actual
agent would quote the lowest support price in each
submarket, while a fully aligned agent would quote the
highest. We therefore perturb this experiment to ensure
that their quotes agree at every floor.

In both auxiliary pairs, conditional on $V$, draw the
two tests independently of each other and of the initial
signal, using the same probabilities as in Step 3 of the
proof of Lemma~\ref{lem:peak}. Posterior changes vanish
by the argument in Appendix~\ref{app:tv}. Full revelation
immediately gives the auxiliary pair earning $G$.

For the other pair, reveal the submarket $d$ and, given
$V=v$, withhold the exact value with probability
\[
    q_h(v)=\left(\frac{h}{g_h(v)}\right)^3.
\]
Otherwise, reveal $v$. Since $g_h(v)\geq h$ and
$g_h(v)/h\to1$ uniformly, $q_h(v)$ is a valid probability
converging uniformly to one.

Conditional on withholding and observing $k$ positive
results among $\ell$ tests, where $0\leq k\leq\ell\leq2$,
the posterior $P$ is obtained by reweighting $D_d$ by
\[
\begin{aligned}
    w(v)
    &=q_h(v)g_h(v)^k(1-g_h(v))^{\ell-k}\\
    &=h^3g_h(v)^{k-3}(1-g_h(v))^{\ell-k}.
\end{aligned}
\]
The exponent $3$ ensures that $w$ remains strictly
decreasing even after two positive results. By the
equal-revenue property, for every support price $p$,
\[
    R_P(p)
    =M_d
    \frac{\mathbb E_{D_d}[w(V)\mid V\geq p]}
    {\mathbb E_{D_d}[w(V)]},
\]
which is strictly decreasing in $p$. Both agents
therefore strictly prefer the lowest feasible support
price whenever trade is possible.

A zero floor is thus optimal before and after the
upgrade, yielding a quote of $M_d$ when the value is
withheld and $v$ otherwise. The common optimal profit is
\[
    B_h
    =M+\sum_d\mu_d
    \mathbb E_{D_d}
    \bigl[(1-q_h(V))(V-M_d)\bigr]
    \longrightarrow M.
\]

Finally, when the original pair is constructed as in
Section~\ref{sec:tightness}, the conditional distribution
of the tests given $V$ is identical across both branches.
Thus, $S_1,S_2$, and $\widetilde X_h$ are mutually
independent conditional on $V$.\hfill$\square$

\subsection{Preserving the Prior}
\label{app:prior}

We show that the perturbed posteriors in Step~2 of the
proof of Lemma~\ref{lem:peak} can still be mixed to
recover $D$ exactly.

View distributions on $\{z_1,\ldots,z_m\}$ as column
vectors. Set $Q_j^0=Q_j$ and let $\mathbf Q^h$ be the
matrix whose $j$th column is $Q_j^h$. Since
\[
    \operatorname{supp}(Q_j^h)=\{z_1,\ldots,z_j\},
\]
the matrix $\mathbf Q^h$ is upper triangular with strictly
positive diagonal entries and hence invertible.

As $\mathbf Q^h\to\mathbf Q^0$, continuity of matrix
inversion gives
\[
    \alpha^h:=(\mathbf Q^h)^{-1}D
    \longrightarrow
    (\mathbf Q^0)^{-1}D=\alpha,
\]
where $\alpha$ is the vector of mixing weights from
Step~1. Since every $\alpha_j>0$, all entries of
$\alpha^h$ remain strictly positive for sufficiently
small $h$.

Finally, by construction,
\[
    D=\sum_{j=1}^m\alpha_j^hQ_j^h.
\]
Summing both sides over the support gives
$\sum_{j=1}^m\alpha_j^h=1$, as each $Q_j^h$ is a
probability distribution.
\hfill$\square$

\subsection{Bounding Posterior Changes}
\label{app:tv}

We show that posterior changes vanish uniformly over all
initial posteriors and test outcomes, including those whose
probabilities vanish as $h\downarrow0$.

Fix any initial posterior $P$, possibly depending on $h$.
Let $P'$ be the posterior after observing a sequence of
$\ell\in\{1,2\}$ test outcomes, of which $k$ are positive.
Dividing the likelihood of this sequence by $h^k$ leaves
the posterior unchanged. Thus, by Bayes' rule,
\[
    P'(v)=\frac{L_h(v)P(v)}{\mathbb E_P[L_h(V)]},
    \qquad
    L_h(v)=
    \left(\frac{g_h(v)}{h}\right)^k
    (1-g_h(v))^{\ell-k}.
\]

Recall from Step~3 of the proof of Lemma~\ref{lem:peak} that
\[
    h\leq g_h(v)\leq h+2h^2.
\]
Hence $L_h(v)\to1$ uniformly in $v$, $k$, and $\ell$.
It follows that
\[
\begin{aligned}
    \TV(P,P')
    &=\frac12\mathbb E_P\left[
        \left|
        \frac{L_h(V)}{\mathbb E_P[L_h(V)]}-1
        \right|
    \right]\\
    &\leq
    \frac{\max_v L_h(v)-\min_v L_h(v)}
         {2\min_v L_h(v)}
    \longrightarrow0.
\end{aligned}
\]

Since this bound is independent of $P$ and uniform over
all test outcomes, taking the maximum over histories yields
\[
    d_\infty(X_h,Y_h)\longrightarrow0.
\]
The same argument applies to the auxiliary experiments
in Appendix~\ref{app:mixing}.
\hfill$\square$